\documentclass[10pt,a4paper]{elsarticle}
\usepackage{amsmath}
\usepackage{booktabs}
\usepackage{array}
\usepackage{lineno,hyperref}
\usepackage{epstopdf} 
\usepackage{color}
\usepackage{lscape}
\modulolinenumbers[5]
\biboptions{sort&compress}
\journal{PRB}
\usepackage{graphicx}

\begin{document}

\begin{frontmatter}
\title{Metallic glasses: excess entropy, entropy of the defect subsystem and its components }

\author[mymainaddress]{E.V. Goncharova}
\author[mymainaddress]{S.L. Scherbakov}
\author[mymainaddress]{A.S. Makarov}
\author[mymainaddress]{R.A. Konchakov}
\author[mymainaddress3]{J.B. Cui} 
\author[mymainaddress3]{G.J. Lyu}
\author[mymainaddress3]{J.C. Qiao}
\author[mymainaddress4]{N.P. Kobelev}
\author[mymainaddress]{V.A. Khonik}
\corref{mycorrespondingauthor}
\ead{v.a.khonik@yandex.ru}
\address[mymainaddress]{Department of General Physics, State Pedagogical University, Lenin Street 86, Voronezh 394043, Russia}
\address[mymainaddress3]{School of Mechanics and Transporation Engineering, Northwestern Polytechnical University, Xi'an 710072, China}
\address[mymainaddress4]{Institute of Solid State Physics, Russian Academy of Sciences, Chernogolovka, Moscow district 142432, Russia}

\begin{abstract}
Using our previously developed method for calculating thermodynamic functions, we determined the excess entropy per atom $\Delta S_{at}$ as a function of temperature and thermal history for 22 metallic glasses (MGs). We find that $\Delta S_{at}/k_B$ ($k_B$ is the Boltzmann constant) lies in the range of 0.4 to 1.2 near room temperature. Within the framework of the interstitialcy theory and utilizing shear modulus data for both the glassy and fully crystallized states, we estimated the concentration of structural defects $c$ which are presumed to govern the structural relaxation behavior in these glasses. This defect concentration varies from 0.018 to 0.045, depending on glass composition. From these estimates, we derived the entropy per defect $s_{def}/k_B$ which is found to be remarkably high, ranging from $\sim$40 to 80.

Applying a general thermodynamic formalism, we then calculated the configurational component of the defect entropy $s_{def}^{conf}$ as a function of $c$. The vibrational contribution $s_{def}^{vib}$ was derived by subtracting $s_{def}^{conf}$ from the total defect entropy $s_{def}$. Our analysis reveals that $s_{def}^{vib}/k_B$ falls within the interval of 30 to 60, thereby constituting the dominant component of the total defect entropy. Notably, the vibrational entropy exhibits a monotonic decrease with increasing defect concentration.  A comprehensive assessment of these findings  corroborates the interstitialcy theory, indicating that the defects controlling structural relaxation in MGs are analogous to dumbbell interstitials (essentially elastic dipoles) in crystalline metals.

\end{abstract}


\end{frontmatter}

\section{Introduction}

A profound understanding of entropy is essential for elucidating the nature of equilibrium melts, supercooled liquids, and glasses. The conceptual evolution of entropy in non-crystalline materials dates back to the mid-twentieth century \cite{KauzmannChemRev1948, Gibbs1958}. In a seminal contribution, Gibbs and DiMarzio \cite{Gibbs1958} developed a description of the glass transition wherein a glass below the glass-transition temperature $T_g$ is frozen into a single configuration, whereas the equilibrium liquid above $T_g$ samples all accessible configurational states. The number of these configurations defines the configurational entropy, which consequently plays a central role. This theory provided the foundation for the Adam--Gibbs approach \cite{AdamJCP1965}, which establishes a direct link between the structural relaxation time and the configurational entropy. Within the Adam--Gibbs framework, the configurational entropy is directly related to the number of minima on the system's potential energy landscape. This conceptual framework remains highly influential and is still extensively employed in contemporary research \cite{Angell1997, SastryNature2001, WangMaterFut2025, CaoJCP2024, KonchakovJETPLett2024}.

The Gibbs--DiMarzio theory further gave rise to an entropic description of the glass transition and structural relaxation in glasses, grounded in the concept of the potential energy landscape. This concept, originally introduced by Goldstein \cite{GoldsteinJCP1969} and subsequently expanded by Debenedetti and Stillinger \cite{DebenedettiNature2001}, among others, postulates that the entropy of a glassy material is determined by the number of accessible minima within the potential energy landscape. Consequently, the configurational entropy is regarded as a fundamental thermodynamic quantity that governs the glass transition. It is now widely accepted that a larger configurational entropy correlates with a more energetically stable and structurally ordered glass \cite{YangJPCL2022}.

On the other hand, Goldstein further pointed out that the excess entropy of a liquid can possess substantial contributions from atomic vibrations \cite{Goldstein1976}. The general concept of the relationship between entropy and atomic vibrations is readily grasped from the properties of a simple quantum harmonic oscillator with an energy level spacing of $\hbar\omega$. A decrease in the vibration frequency $\omega$ leads to a reduction in the spacing between the levels. For a given thermal energy $k_BT$, such a reduction increases the number of thermally accessible states, which, according to Boltzmann's principle, results in a higher entropy, as expressed in the high-temperature limit by the simple relation $S_{vib} \approx k_B\left(1-\ln \frac{\hbar\omega}{k_BT}\right)$ \cite{Planck2001}. Following Goldstein's seminal insight \cite{Goldstein1976}, the configurational and vibrational contributions to the excess entropy across the glass transition have been individually assessed for a variety of glass-forming systems \cite{SastryNature2001, GujratiJCP1980, OzawaJCP2018, JohariJCP2000, YangJPCL2022, CaoJCP2024}, including metallic glasses (MGs) \cite{SmithNatPhys2017}.

The methodologies employed to calculate the configurational and vibrational contributions to entropy differ considerably. At present, the configurational entropy of multicomponent metallic glass-forming systems is most commonly estimated using the ideal-solution mixing entropy approximation:

\begin{equation}
\Delta S_{mix}=-R\sum^N_{i=1}{c_ilnc_i}, \label{Smix}
\end{equation}
where $R$ is the universal gas constant, $c_i\ $  is the atomic fraction of the $i-$th element, and $N$ is the number of elements \cite{YehJOM2025}. The mixing entropy $\Delta S_{mix}$ thus defined characterizes the degree of disorder introduced upon alloy preparation. Although this definition does not directly yield the mixing entropy of a metallic glass, it nevertheless serves as a useful metric for quantifying the compositional complexity of an alloy, as discussed in Ref.~\cite{HeJOM2017}. In addition, it has been proposed to compute the mismatch entropy, which further accounts for the atomic sizes and the packing density of the glassy structure \cite{TianqingActaMater2023}.

The vibrational entropy is commonly obtained from computational models through evaluation of the vibrational density of states (VDOS), see e.g. Refs.~\cite{CaoJCP2024, KruglovSciRep2017, SmithNatPhys2017}. This approach, based on first-principles (\textit{ab initio}) or classical atomistic simulations, is the most prevalent. Experimentally, the VDOS can be determined from inelastic neutron scattering measurements \cite{SmithNatPhys2017}. Alternatively, the vibrational entropy may be computed from molecular dynamics simulations by means of thermodynamic integration, where it is expressed as the temperature derivative of the Helmholtz free energy \cite{SastryNature2001}.

Specifically for MGs, calculations of the entropy and other thermodynamic functions date back to the 1990s \cite{OhsakaApplPhysLett1993,BuschJAP1998}, and a substantial body of literature on this subject has accumulated since then \cite{WildeApplPhysLett1994,LuJNCS1999,GladeJAP2000,FechtMaterSciEng2004,LadJNCS2004,KunoMRSSympProc2004,BuschMRSBull2007,SinghTCA2012,JiangJALCOM2020,NeuberActamater2021}. A common framework adopted in these studies involves utilizing heat-capacity data for the liquid state and/or below the glass transition temperature $T_g$, together with the enthalpy and entropy of fusion, to evaluate the thermodynamic functions (including the entropy) of the supercooled liquid or glassy state relative to the corresponding crystalline phase. These functions are subsequently employed to assess the glass-forming ability and the crystallization kinetics. However, the physical properties of the glassy solid state have remained outside the scope of these investigations.

A direct route to computing the entropy of a solid glass is through integration of its heat-capacity data over a broad temperature range via $\int (C_p/T)\,dT$. In practice, however, this approach is severely limited for MGs because it demands highly accurate heat-capacity data for a wide temperature range, which are seldom available. Recently, this difficulty has been largely circumvented by determining the excess entropy of the glassy solid relative to its crystalline counterpart \cite{MakarovJPCM2021, MakarovJETPLett2022}.

In the present work, we adopt and further extend the existing methodology to compute the entropy of the defect subsystem in MGs and to decompose it into configurational and vibrational contributions. Our analysis demonstrates that the vibrational entropy of defects constitutes the predominant contribution, which enables us to draw essential conclusions about the nature of these defects and their role in structural relaxation.

\section{Determination of the entropy of the defect subsystem}
\subsection{General comments}
It is now widely accepted that the physical properties of MGs  are largely governed by so-called ``defects''—localized regions that mediate structural relaxation in response to thermal, mechanical, or other external stimuli. Numerous concepts and models of such defects have been proposed in the literature, including free volumes \cite{SpaepenActaMetall1977,ArgonActaMetall1979}, shear transformation zones \cite{FalkPhysRevE1998}, flow units \cite{WuScrMater2017,WangNatSciRev2018}, and quasi-point defects \cite{QiaoProgMaterSci2019}, among others. A comprehensive discussion of defect models in MGs is beyond the scope of the present work. In this study, we employ the interstitialcy theory (IT), which we consider the most suitable framework for describing the diverse relaxation phenomena observed in MGs.

The IT was originally proposed by Granato \cite{GranatoPRL1992,GranatoEurJPhys2014} and has since undergone numerous refinements, as recently reviewed in Ref.~\cite{KobelevUFN2023}. According to the IT, the melting of simple crystals is associated with the rapid generation of interstitial defects in a dumbbell configuration. In the liquid state, these defects retain their structural identity, and upon subsequent quenching of the melt, they become frozen into the solid glass. Subsequent relaxation phenomena in the glass originate from changes in the concentration of these defects, which can also be interpreted as elastic dipoles \cite{KobelevJNCS2015}. This approach provides a quantitative description of numerous relaxation phenomena in metallic glasses (see Ref.~\cite{KobelevUFN2023} and subsequent works \cite{MakarovSolStateCommun2025,KhmyrovMatChemPhys2025,MakarovJNCS2025}).

An applied external shear stress induces anelastic atomic rearrangements involving about two dozen atoms in the vicinity of the defect core, which results in a reduction of the glass shear modulus—an effect known as the diaelastic response. The magnitude of this response can be employed to estimate the defect concentration. Moreover, a salient feature of these defects is that their VDOS exhibits low-frequency modes, with characteristic frequencies well below the Debye frequency. It is this reduction in atomic vibration frequencies, which leads to an increase in the entropy. Thus, the large vibrational entropy of such defects constitutes a fundamental ingredient of the interstitialcy theory.

Within the framework of the present work, it is essential that, from an \textit{energetic standpoint} (not structural), the IT treats the glassy state as a crystal containing defects. This key assumption is inherently embedded in the theory and is further corroborated by direct experimental evidence. Specifically, the elastic energy of interstitial-type defects (which are essentially elastic dipoles) can be readily calculated. These defects govern the elastic softening of the glass and are annihilated upon crystallization, releasing their stored elastic energy as heat. This prediction has been confirmed experimentally: the computed elastic energy of the  defect subsystem agrees, within experimental uncertainty, with the measured enthalpy of crystallization \cite{KobelevJNCS2015_2, AfoninActaMater2016}. Moreover, the calculated temperature dependence of the elastic energy of the defect subsystem reproduces the excess internal energy of the metallic glass to within 10–15\% \cite{MakarovJETPLett2022}. This finding implies that the excess entropy of the glass is likewise governed by its defect subsystem \cite{MakarovJETPLett2022}. Consequently, the determination of the entropy of the defect subsystem reduces to the calculation of the total excess entropy of the glass. A method for performing such a calculation in metallic glasses has recently been proposed \cite{MakarovJPCM2021, MakarovJETPLett2022}.

\subsection{Calculation of  defect entropy components}

Let us calculate the entropy per defect $s_{def}$ and its compositional $s_{def}^{conf}$ and vibrational $s_{def}^{vib}$ components. Let $N$ be the total number of atoms. The total excess entropy of these atoms can be written as 
\begin{equation}
\Delta S = N \, \Delta S_{at}, \label{Stotal}
\end{equation}
where $\Delta S_{at}$ is the excess entropy per atom. The number of defects is
\begin{equation}
N_{\text{def}} = c \, N. \label{Ndef}
\end{equation}
where $c$ is the defect concentration. The total entropy per defect then becomes
\begin{equation}
s_{def} = \frac{\Delta S}{N_{\text{def}}}=\frac{\Delta S_{at}}{c}.  \label{Sdef}
\end{equation}

Let us determine the configurational  component of the defect entropy $s_{def}^{conf}$. The configurational entropy $\Delta S_{def}^{conf}$ for $N_{def}$ defects randomly distributed in an array of $N$ atoms can be calculated using Boltzmann's formula,
\begin{equation}
\Delta S_{def}^{conf} = k_B \ln \Omega, \label{Sdefconf}
\end{equation}
where $k_B$ is the Boltzmann's constant and $\Omega$ is the number of ways to arrange $N_{def}$ defects on $N$ sites, which can be accepted as
\begin{equation}
\Omega = \frac{N!}{N_{def}! (N - N_{def})!}. \label{Omega}
\end{equation}

Using Stirling’s approximation ($\ln x! \approx x \ln x - x$) this equation can be rewritten as 
\begin{equation}
\ln \Omega = N \ln N - N_{def} \ln N_{def} - (N - N_{def}) \ln (N - N_{def}). \label{LogOmega}
\end{equation}
Therefore, the configurational entropy of the defect subsystem becomes
\begin{equation}
\Delta S_{def}^{conf} = k_B \left[ N \ln N - N_{def} \ln N_{def} - (N - N_{def}) \ln (N - N_{def}) \right]. \label{Sdefconffin}
\end{equation}

The configurational entropy per defect is given by the derivative $s_{def}^{conf} = \frac{\partial \Delta S_{def}^{conf}}{\partial N_{def}}$. Using Eq.(\ref{Sdefconffin}), one then arrives at

$s_{def}^{conf}=\frac{\partial \Delta S_{def}^{conf}}{\partial N_{def}} = k_B \left[ -\ln N_{def} - 1 + \ln (N - N_{def}) + 1 \right] = k_B \ln \left( \frac{N - N_{def}}{N_{def}} \right). $ \label{Sconfperdef}


Therefore, one determines the compositional component of the defect entropy as

\begin{equation}
s_{def}^{conf} = k_B \ln \left( \frac{1 - c}{c} \right), \label{defconffin}
\end{equation}
which naturally depends on the defect concentration $c$. 

Accepting next that the total entropy per defect is given by the sum of its compositional $s_{def}^{conf}$ and vibrational $s_{def}^{vib}$ components, the last summand then becomes  

\begin{equation}
s_{def}^{vib}=s_{def}-s_{def}^{conf}, \label{Vibrentropy} 
\end{equation}
where $s_{def}$ is the total entropy per defect. 

The  entropy $s_{def}$ can be derived from experimental calorimetric data, whereas the defect concentration $c$ is assessable within the IT framework using  high-frequency shear modulus data. The application of this general methodology for evaluating the defect entropy and its  components is outlined below.

\section{Experimental details}

The glasses under study (Table 1) were prepared as plates of 2 mm thickness by melt suction. The amorphous nature of cast specimens was confirmed by X-ray diffraction.

Differential scanning calorimetry (DSC) was performed using a Hitachi DSC 7020 in flowing $N_2$ (99.999$\%$ pure) atmosphere. The instrument was calibrated using the melting points and enthalpies of 99.99$\%$ pure In, Sn, Pb and Al. Every glass composition was tested as follows: \textit{i}) an initial sample was heated with empty reference DSC cell  up to the temperature of the complete crystallization $T_{cr}$ and cooled down to room temperature; this sample was next moved into the reference cell; \textit{ii}) a new initial sample of nearly the same mass (50-70 mg) was tested up to $T_{cr}$. This procedure allowed calculating the differential heat flow $\Delta W=W_{gl}-W_{cr}$, where $W_{gl}$ and $W_{cr}$ are the heat flows coming from glass and counterpart crystal, respectively. This differential heat flow was next used to calculate the excess entropy $\Delta S$ as described in the next Section. 

Room temperature shear modulus $G_0$ of MGs listed in Table 1 was either taken from literature or measured by the resonant ultrasound spectroscopy (RUS) using a set-up similar to that described in Ref.\cite{BalakirevRevSciInstrum2019}. The shear modulus  $\mu$ at room temperature after crystallization  was determined by the electromagnetic transformation (EMAT) method as $\mu=G_0\frac{f_{cr}^2}{f_{0}^2}$, where $f_0$ and $f_{cr}$ are the transverse resonant vibration frequencies of the sample in the initial state and after crystallization, respectively.

\section{Results}

The differential heat flow $\Delta W$, derived from DSC experiments performed on the glass and on the same specimen after complete crystallization as described above, allows for the calculation of the excess entropy of the glass as a function of temperature \cite{MakarovJPCM2021,MakarovJETPLett2022},
\begin{equation}
\Delta S(T)=\frac{1}{\dot{T}}\int_T^{T_{cr}}\frac{\Delta W(T)}{T}\,\mathrm{d}T, \label{DeltaS}
\end{equation}
where $T_{cr}$ is the temperature of the complete crystallization and $\dot{T}$ is the heating rate. It is seen that as current temperature approaches $T_{cr}$, the integral (\ref{DeltaS}) turns to zero. This means that the excess entropy defined by this equation is determined solely by the properties of the glass.

\begin{figure}[t]
\begin{center}
\includegraphics[scale=0.7]{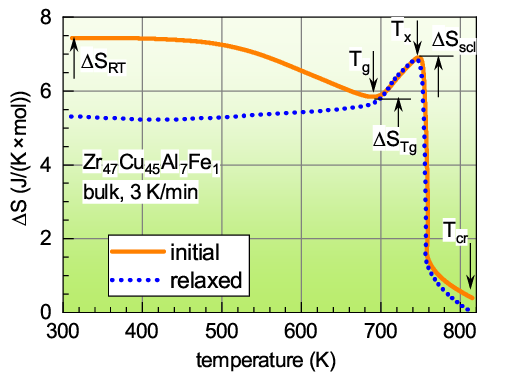}
\caption[*]{\label{Fig1.eps} Temperature dependence of the excess entropy $\Delta S$ for bulk glassy Zr$_{47}$Cu$_{45}$Al$_7$Fe$_1$ in both the initial and relaxed states, calculated via Eq.(\ref{DeltaS}) at a heating rate of 3 K/min, is shown. The $\Delta S$ values at room temperature (RT), at the glass transition $T_g$, and at the end of the supercooled liquid (SCL) range are marked, along with the crystallization onset ($T_x$) and full crystallization ($T_{cr}$) temperatures. } 
\end{center}
\end{figure}

An example of  excess entropy calculation using Eq.(\ref{DeltaS}) is shown in Fig.\ref{Fig1.eps}, which gives $\Delta S$ temperature dependence for glassy Zr$_{47}$Cu$_{45}$Al$_7$Fe$_1$ in the initial state and after relaxation performed by heating into the supercooled  liquid state (i.e. into the range $T_g< T< T_x$, where $T_x$ is the crystallization onset temperature) and subsequent slow cooling. Upon heating from room temperature, $\Delta S$ remains nearly constant until $T\approx 500$ K. Beyond this point, the decrease in $\Delta S$ arises from exothermic structural relaxation, which proceeds up to the glass transition temperature $T_g$. Thereafter, the excess entropy increases above $T_g$ as a consequence of structural disordering within the supercooled liquid \cite{MakarovIntermetallics2023}. The crystallization onset at $T_x$ eventually causes a steep decline in $\Delta S$, which falls to zero at the full crystallization temperature $T_{cr}$. Preliminary relaxation brings about a marked reduction in the excess entropy at room temperature, which is ascribed to structural ordering.

Thus, heating to $T_g$ erases the memory of the thermal history. The temperature dependence of $\Delta S$, exemplified in Fig.~1, is characteristic of all MGs studied.

\section{Discussion}
\subsection{Defect concentration}

\begin{table}[h]
\begin{center}
\small
\caption{Shear susceptibility $\beta$, defect concentration $c$ calculated with Eq.(\ref{c}) for  the initial and relaxed states ($c_{ini}$ and $c_{rel}$, respectively).} 
 
\begin{tabular}{p{8pt}p{100pt}p{40pt}p{30pt}p{30pt}}
\hline
No & Glasses (at.\%) & $\beta$ &  $c_{ini}$ & $c_{rel}$  \\
\hline
1 & Cu$_{49}$Hf$_{42}$Al$_{9}$ & 21.4 \cite{MakarovJETPLett2022} & 0.0183 & 0.0146 \\
2 & La$_{55}$Al$_{25}$Co$_{20}$ & 20.9 \cite{MakarovIntermetallics2017} & 0.0222 & 0.0173 \\
3 & La$_{55}$Ni$_{10}$Al$_{35}$ & 20.0 & 0.0302 & 0.0267 \\
4 & Pd$_{40}$Cu$_{30}$Ni$_{10}$P$_{20}$& 19.3 \cite{MakarovIntermetallics2017} & 0.0281 & 0.0246 \\
5 & Pd$_{40}$Ni$_{40}$P$_{20}$ & 14.6 \cite{MakarovIntermetallics2017} & 0.0452 & 0.0380 \\
6 & Pd$_{43.2}$Cu$_{28}$Ni$_{8.8}$P$_{20}$ & 13.2 \cite{MakarovJETP2022} & 0.0201 & 0.0151 \\
7 & Pt$_{42.5}$Cu$_{27}$Ni$_{9.5}$P$_{21}$ & 18.0 \cite{MakarovIntermetallics2023} & 0.0266 & 0.0219 \\
8 & TiZrHfCuNiBe & 20.0 \cite{MakarovJETPLett2022} & 0.0211 & 0.0162 \\
9 & Ti$_{32.8}$Zr$_{30.2}$Cu$_{9}$Ni$_{5.3}$Be$_{22.7}$& 20 & 0.0220 & 0.0173 \\
10& Zr$_{35}$Hf$_{13}$Al$_{11}$Ag$_{8}$Ni$_{8}$Cu$_{25}$& 20 & 0.0206 & 0.0162 \\
11& Zr$_{57}$Nb$_{5}$Al$_{10}$Cu$_{15.4}$Ni$_{12.6}$& 20 & 0.0288 & 0.0241 \\
12& Zr$_{46}$(Cu$_{4/5}$Ag$_{1/5}$)$_{46}$Al$_{8}$	& 18.3 \cite{MakarovJETPLett2022} & 0.0262 & 0.0220 \\
13& Zr$_{46}$Cu$_{46}$Al$_{8}$ & 18.7 \cite{MakarovIntermetallics2017} & 0.0167 & 0.0127 \\
14& Zr$_{47.5}$Cu$_{47.5}$Al$_{5}$ & 17.9 \cite{MakarovJETPLett2022} & 0.0262 & 0.0218 \\
15& Zr$_{47}$Cu$_{45}$Al$_{7}$Fe$_{1}$& 19.2 \cite{MakarovJETPLett2022} & 0.0220 & 0.0183 \\
16& Zr$_{48}$Cu$_{34}$Ag$_{8}$Al$_{8}$Pd$_{2}$ & 20 & 0.0221 & 0.0171 \\
17& Zr$_{48}$Cu$_{48}$Al$_{4}$  & 19.2 \cite{MakarovJETPLett2022} & 0.0255 & 0.0227 \\
18& Zr$_{50}$Cu$_{40}$Al$_{10}$ & 20.0 \cite{MakarovJETPLett2022} & 0.0288 & 0.0254 \\
19& Zr$_{52.5}$Ti$_{5}$Cu$_{17.9}$Ni$_{14.6}$Al$_{10}$ & 16.0 \cite{MakarovJETPLett2022} & 0.0198 & 0.0134 \\
20& Zr$_{65}$Al$_{10}$Ni$_{10}$Cu$_{15}$ & 19.3 \cite{MakarovJETP2022} & 0.0381 & 0.0343 \\
21& Zr$_{46}$Cu$_{45}$Al$_{7}$Ti$_{2}$& 21.1 \cite{MakarovJETP2022} & 0.0282 & 0.0244 \\
22& Zr$_{50}$Cu$_{34}$Ag$_{8}$Al$_{8}$ & 20 & 0,0216 & 0,0166 \\

\hline
\end{tabular}
\end{center}
\label{onecolumntable}
\end{table}
\normalsize

Calculation of the configurational entropy presented above in Section 2.2 relies on the knowledge of the defect concentration $c$. As discussed in Section 2.1, the defect structure of MGs can be interpreted within the Interstitialcy theory \cite{GranatoPRL1992,GranatoEurJPhys2014,KobelevUFN2023} as an ensemble of interstitial dumbbell-type defects (elastic dipoles) that are sensitive to shear stress. 

Anelastic atomic displacements associated with these defects reduce the unrelaxed (high-frequency) shear modulus $G$, thereby giving rise to the diaelastic effect. The magnitude of this reduction effectively provides a measure of the defect concentration. Within the IT, the dependence of the shear modulus $G$ on the defect concentration $c$ is expressed as $G=\mu\;exp(-\alpha\beta c)$, where $\mu$ is the shear modulus of the counterpart crystal, $\beta$ is the dimensionless shear susceptibility, which represents a universal integral parameter relating the shear softening, heat effects, anharmonicity of interatomic interaction and defect structure of MGs \cite{MakarovIntermetallics2017}. The dimensionless quantity $\alpha$, estimated to be of order unity, constitutes the second invariant of the defect strain field \cite{KobelevJNCS2015}. This is the key equation of the IT, indicating that the shear modulus reduces to the value for the crystalline counterpart as the defect concentration tends to zero.

Using this equation, the defect concentration can be calculated as
\begin{equation}
c=\frac{1}{\alpha\beta}\;ln\left(\frac{\mu}{G}\right). \label{c}
\end{equation}
The shear susceptibility $\beta$ can be determined experimentally; its values fall within a relatively narrow range, $13 \leq \beta \leq 25$ \cite{MakarovIntermetallics2017,MitrofanovJALCOM2016}. For the numerical estimates presented below, we employ either the known $\beta$ values for each glass or the average value $\beta = 20$, as listed in Table~1. The dimensionless parameter $\alpha$ cannot be obtained directly from experiment. Nevertheless, indirect estimates for MGs yield a value of $\alpha \approx 0.6$ \cite{MakarovJNCS2021}.\footnote{It should be noted that molecular dynamics simulations of crystalline Al, Ag, Cu, Ni, and Fe$_{20}$Ni$_{20}$Cr$_{20}$Co$_{20}$Cu$_{20}$ give quite similar $\alpha$ values, all lying within the narrow range $0.50 \leq \alpha \leq 0.76$ \cite{MakarovJNCS2021}.} The defect concentration $c$, calculated using Eq.~(\ref{c}) with the above values of $\alpha$ and $\beta$, is given in Table~1. The room-temperature defect concentration for the different MGs is seen to vary in the range $0.018 \leq c \leq 0.045$, while structural relaxation reduces it by a few percent.

\subsection{General estimates of the entropy per defect and its components}

 The average per-atom excess entropy calculated at room temperature for all MGs listed in Table 1 gives 
 $\frac{\overline{\Delta S_{at}}}{k_B}=\frac{\overline{\Delta S}}{k_BN_A}=0.84$ in units of $k_B$. This value is notably bigger than the excess entropy of $0.27\;k_B$ per atom previously reported for Cu-Zr glasses from inelastic neutron scattering measurements \cite{SmithNatPhys2017}.

Taking the average defect concentration, $\overline{c}=(0.012+0.030)/2=0.021$, the excess entropy per defect is then obtained from Eq.~(\ref{Sdef}) as $\frac{s_{def}}{k_B}=\frac{\overline{\Delta S_{\mathrm{at}}}}{\overline{c}\,k_B}=40$. Using Eq.(\ref{defconffin}), the configurational entropy per defect is obtained as $\frac{s_{def}^{conf}}{k_B}= \ln\left(\frac{1-\overline{c}}{\overline{c}}\right) = \ln\left(\frac{1-0.021}{0.021}\right) \approx 3.8$. Finally, the vibrational entropy per defect can be found with Eq.(\ref{Vibrentropy}) as $\frac{\overline{s_{def}^{vib}}}{k_B}=\frac{\overline {s_{def}}}{k_B}-\frac{\overline {s_{def}^{conf}}}{k_B}=40-3.8=36.2$. 

We therefore conclude that the vibrational component dominates the defect entropy. Let us now evaluate the validity of this conclusion.

First, it is instructive to compare the configurational entropy per defect derived above from general thermodynamic considerations (Eq.\ref{defconffin}) with the corresponding estimate given by Granato within the Interstitialcy theory. Using the IT, Granato derived $\frac{s_{def}^{conf}}{k_B}=1+ln\frac{Z}{c}$, where $Z=3$ is the number of independent configurations of an interstitialcy defect and $c$ the defect concentration  \cite{GranatoEurJPhys2014}. Accepting $c=\overline{c}=0.021$, one arrives at $\frac{s_{def}^{conf}}{k_B}\approx 5$. Given the approximate nature of this formula, the calculation presented above may be considered consistent with Granato's estimate. To the best of our knowledge, no other estimates of the configurational entropy of the defect subsystem in metallic glasses are available.

It is important to emphasize that the conclusion regarding the dominant contribution of the vibrational entropy of defects is highly robust. This robustness arises from two factors: i) defect concentration estimates from independent models are consistently of the order of a few percent (e.g., \cite{WangJApplPhys2013}), and ii) the excess entropy values for metallic glasses are derived directly from experimental data. Moreover, even if one assumes a significant underestimation of the defect concentration, this conclusion remains valid. For instance, at $c = 0.06$, the corresponding estimates yield a value of 2.7 for the configurational contribution and approximately 10.5 for the vibrational contribution. It is worth emphasizing that the conclusion regarding the dominance of the vibrational entropy of defects is not merely consistent with this interpretation; rather, it is a foundational postulate of the IT, which inherently ascribes a dominant role to the vibrational entropy of structural defects.

It is also noteworthy that Smith \textit{et al.} \cite{SmithNatPhys2017} calculated the excess entropy using the total VDoS of the glass. This approach implicitly assumes a uniform contribution from all atoms in the system to the excess entropy. In contrast, we argue that the excess entropy of a glass is primarily localized within its defect subsystem. Accordingly, the vibrational contribution to this entropy must be evaluated using the vibrational spectrum specific to the defect-associated atoms.

The VDoS of the defect subsystem differs significantly from the dome-shaped total VDoS averaged over all atoms. It exhibits one or several pronounced low-frequency peaks—commonly identified as the boson peak(s) \cite{JaksePRB2012}—in the terahertz frequency range (around 1 THz) \cite{JaksePRB2012, KonchakovJPhysConMatt2019, KonchakovJETPLett2022}. The presence of an excess of low-energy vibrational excitations (quasi-localized soft modes) in glasses, which are interpreted as structural defects, is well established \cite{JiangAPL2017}. However, the contribution of these specific modes to the total vibrational entropy, as probed by inelastic neutron scattering, may be systematically underestimated owing to the inherent insensitivity of this technique to low-frequency phonons.

\subsection{Entropy characteristics as a function of the defect concentration}
\subsubsection{Entropy per atom}

\begin{figure}[t]
\begin{center}
\includegraphics[scale=0.7]{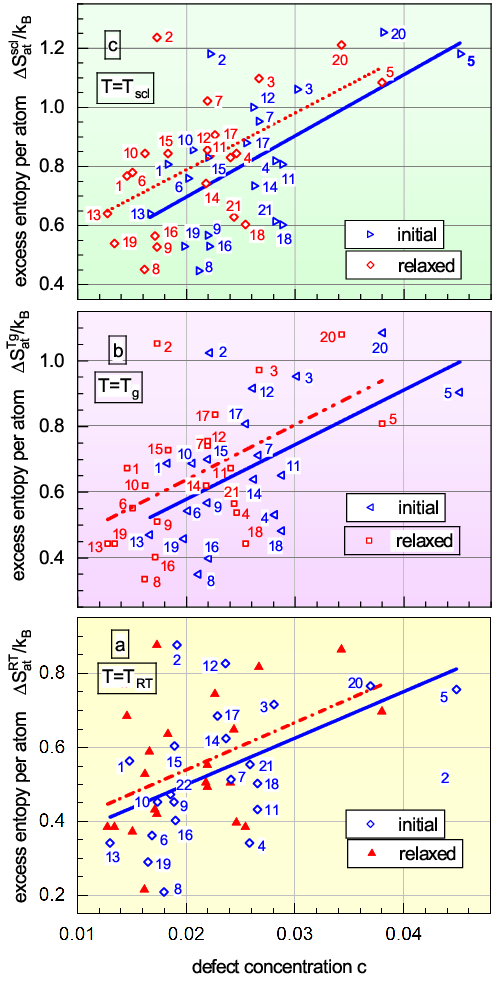}
\caption[*]{\label{Fig2.eps} Excess entropy per atom $\Delta S_{at}/k_B$ as a function of the defect concentration $c$ for MGs in the initial and relaxed states at room temperature (a), glass transition temperature (b) and in the end of the supercooled liquid state (c). The numbers correspond to MGs listed in Table 1. The lines give the least square fits. It is seen that $\Delta S_{at}/k_B$ increases with $c$ in all cases, as one would expect.   } 
\end{center}
\end{figure}

As noted above, we assume that the excess entropy of a glass is governed by its defect subsystem. Therefore, one expects that higher defect concentrations lead to larger excess entropy per atom $\Delta S_{at}/k_B$. This is verified in Fig.~\ref{Fig2.eps} for the MGs listed in Table~1, in both initial and relaxed states, at room temperature (a), at the glass transition temperature (b), and at the end of the supercooled liquid region (c) (the corresponding entropy/temperature designations are shown in Fig.~\ref{Fig1.eps}). It is seen that $\Delta S_{at}/k_B$ increases markedly with $c$ for both initial and relaxed states at all temperatures, as one would expect. 

It is also noteworthy that the excess entropy per atom $\Delta S_{at}/k_B$ is remarkably high at all temperatures, ranging from approximately $0.4$ to $1.2\,k_B$. These values are quite  comparable with the melting entropy of simple metals, which is about $1.2k_B$ per atom (Richards' rule \cite{SpaepenPhilMag2005}). This underscores the central role of excess entropy in the supercooled liquid state of MGs.

The scatter observed in Fig.~\ref{Fig2.eps} (and in the subsequent plots shown in Figs.~\ref{Fig3.eps} and~\ref{Fig5.eps}) is largely governed by uncertainties in the defect concentration, which arise primarily from inaccuracies in the parameters $\alpha$ and $\beta$ that define $c$ (see Eq.~(\ref{c})). Second, certain ambiguity may stem from an insufficiently precise definition of the crystalline counterpart, which could affect the choice of its shear modulus and consequently the determination of the defect concentration. It should also be noted that a thermodynamic driving force may induce uncontrolled clustering of dumbbell-type interstitial defects, as discussed in \cite{KonchakovJPhysConMatt2019}. This clustering would be expected to modify the parameters $\alpha$ and $\beta$, thereby altering the defect concentration evaluated from Eq.~(\ref{c}). Notwithstanding these potential inaccuracies, Fig.~2 reveals a clear increase in the excess entropy per atom with increasing defect concentration.

\subsubsection{Entropy per defect}

\begin{figure}[t]
\begin{center}
\includegraphics[scale=0.7]{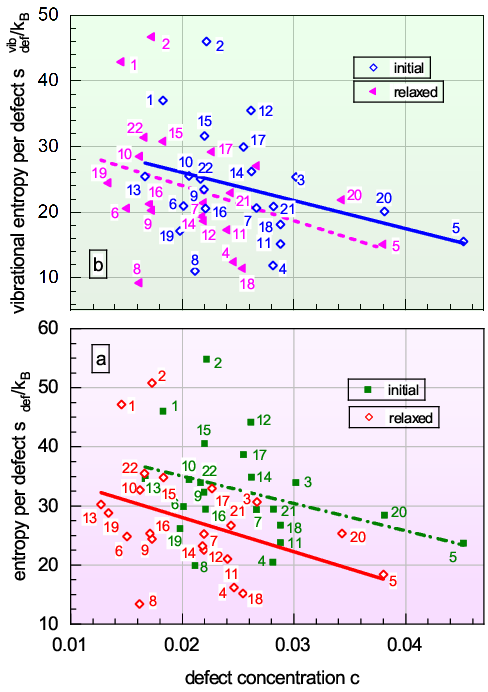}
\caption[*]{\label{Fig3.eps} Total  entropy per defect $s_{def}/k_B$ (a) and vibrational entropy per defect $s_{def}^{vib}/k_B$ and as a function of the defect concentration $c$ for MGs in the initial and relaxed states. The lines give the least square fits. It is seen that  the entropies $s_{def}/k_B$ and $s_{def}^{vib}/k_B$ decrease with the defect concentration.  } 
\end{center}
\end{figure}

We now consider the defect entropy and its components. Figure~\ref{Fig3.eps}a shows the total entropy per defect $s_{def}/k_B$, obtained from Eq.~(\ref{Sdef}) for the MGs investigated. The solid lines are least-squares fits for the initial and relaxed states. The defect entropies are notably high, ranging from $20$ to $80$ (in units of $k_B$). As expected, the $s_{def}/k_B$ values for the relaxed state are slightly lower than those for the initial state, consistent with the effect of structural relaxation.

Third, and of particular note, the defect entropy \textit{decreases} with increasing defect concentration. Although this dependence may seem counterintuitive at first glance, it is entirely consistent with the original IT  \cite{GranatoEurJPhys2014}. According to the IT, this effect is a direct consequence of enhanced interactions among dumbbell-type interstitial defects at higher concentrations. These interactions dampen the vibrational amplitudes of the defect-associated atoms and elevate their resonant frequencies, ultimately leading to an entropy reduction, as noted in the Introduction. An additional possible cause for the decrease in defect entropy with rising concentration is the aforementioned clustering of defects, as proposed in Ref.\cite{KonchakovJPhysConMatt2019}. In that scenario, an increase in defect concentration likewise raises the vibrational resonant frequencies, resulting in a corresponding entropy drop.

Figure~\ref{Fig3.eps}b shows the concentration dependence of the vibrational defect entropy $s_{def}^{vib}/k_B$, evaluated from Eq.~(\ref{Vibrentropy}) for the initial and relaxed MGs. Two main observations are noteworthy. First, similar to the total entropy (Fig.~\ref{Fig3.eps}a), the vibrational component decreases as the defect concentration rises. Second, the vibrational entropy is remarkably high, only slightly smaller than the total entropy. Consequently, a comparison of the data in panels (a) and (b) of Fig.~\ref{Fig3.eps} substantiates the above claim regarding the dominant role of the vibrational contribution.

Meanwhile, the conclusion regarding the dominant vibrational entropy contribution is in full agreement with the IT. As noted above, this theory rests on this premise, since it is precisely the dominant vibrational entropy that creates the second minimum in the concentration dependence of the Gibbs free energy (the deep first minimum corresponds to the defective crystalline structure) \cite{GranatoPRL1992,GranatoEurJPhys2014}. This second (shallow) energy minimum thermodynamically stabilizes a metastable supercooled melt with a characteristic concentration of interstitial-type dumbbell defects. It is this defect concentration that becomes frozen-in upon quenching the melt, thereby determining the reduced shear modulus of the glass (diaelastic effect) and linking its relaxation properties to the defect subsystem \cite{KobelevUFN2023}.

It is instructive to estimate the softening of the vibrational resonant modes within the harmonic quantum oscillator model, using the defect-averaged vibrational entropy \(\frac{\overline{s_{\rm vib}}}{k_B} = 36.2\) derived above (Section~5.2) as an input. Assuming that the defect comprises \(N = 20\) atoms (consistent with Granato's estimate~\cite{GranatoEurJPhys2014})\footnote{The parameter \(N\) here represents an effective number of atoms whose vibrational spectrum is substantially softened by the defect. While the core of an interstitial dumbbell consists of only two atoms, the strong lattice distortion extends to neighbouring sites. Therefore, \(N\) should be interpreted as the size of the affected cluster encompassing the defect core and its nearest coordination spheres, which is consistent with the continuum estimate of the defect volume.} and that these atoms vibrate with a common resonant frequency \(\omega_R\), the vibrational entropy per atom within the defect can be expressed as
\begin{equation}
\frac{s_{\rm at}^{\rm def}}{k_B} = \frac{\overline{s_{\rm vib}}}{N k_B} = \frac{36.2}{20} \approx 1.8. \label{sdefat_kb}
\end{equation}

If the atoms in defect-free regions are considered to vibrate with a single Einstein frequency \(\omega_E\), the entropy formula for a harmonic quantum oscillator (see Introduction) yields
\begin{equation}
\frac{s_{\rm at}^{\rm def}}{k_B} = \ln\frac{\omega_E}{\omega_R} \approx 1.8,
\end{equation}
from which it follows that
\begin{equation}
\frac{\omega_E}{\omega_R} \approx e^{1.8} \approx 6 .
\end{equation}
Thus, the vibrational frequency \(\omega_R\) of atoms within a defect is roughly six times lower than the frequency \(\omega_E\) in defect-free regions. This result aligns well with Granato's estimate, $5\leq \omega_E / \omega_R \leq 7$ \cite{GranatoEurJPhys2014,GranatoJNonCrystSol2006}. Therefore, even this simplified model correctly captures the substantial defect-induced vibrational softening.
 
 Finally, it should be noted that the high values of the defect vibrational entropy $\frac{s_{vib}}{k_B}$ correlate with the high defect formation entropy (a few or several tens of $k_B$-units as reported earlier \cite{MakarovJPCM2021}). Besides that, the high $\frac{s_{vib}}{k_B}$ agree  with the relatively large entropy of defect reorientation under sign-alternating loading (4--15 in $k_B$-units), as recently demonstrated in Ref.~\cite{AfoninJALCOM2024}. Although the vibrational entropy of defects and their reorientational entropy are not identical, the significant magnitude of both quantities is noteworthy.

\subsubsection{Effect of structural relaxation}

Figures \ref{Fig2.eps}a and \ref{Fig3.eps}a,b demonstrate the averaged effect of structural relaxation on the entropy. However, the  large data scatter obscures this effect for particular MGs. Meanwhile, the effect of structural relaxation on the vibrational entropy can be effectively traced in the following way. 

Calorimetric experiments performed in the present study enable calculation of the heat of structural relaxation via subtraction of the thermal effects related to initial and relaxed samples as follows:
\begin{equation}
\Delta H_{SR}=\frac{1}{\dot{T}}\left[\int_{T_{RT}}^{T_{cr}}\left(\Delta W_{ini}-\Delta W_{rel}\right)\;dT\right], \label{Hsr}
\end{equation}
where $\Delta W_{ini}$ and $\Delta W_{rel}$ are the differential heat flows (see Experimental details above) coming from initial and relaxed MGs, respectively, and $T_{RT}$ is the room temperature. Relaxation was performed by heating of samples to a temperature $T_{rel}$ in the middle of the supercooled liquid range, $T_g\leq T_{rel}\leq T_{cr}$, and subsequent slow cooling.

\begin{figure}[t]
\begin{center}
\includegraphics[scale=0.8]{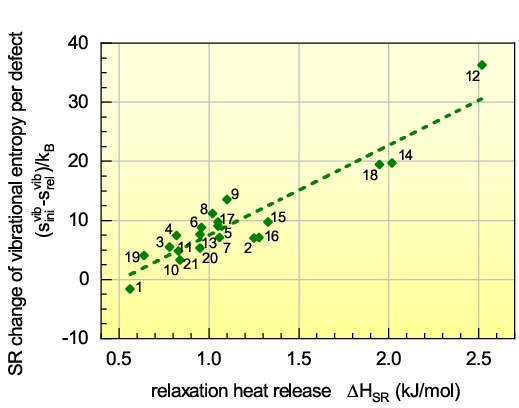}
\caption[*]{\label{Fig4.eps} Vibrational entropy  per defect $(s_{ini}^{vib}-s_{rel}^{vib})/k_B$ as a function of the heat release $\Delta H_{SR}$ due to structural relaxation calculated with Eq.(\ref{Hsr}). The numbers give MGs' compositions according to Table 1.     } 
\end{center}
\end{figure}

Figure \ref{Fig4.eps} shows the change of the defect vibrational entropy $(s_{ini}^{vib}-s_{rel}^{vib})/k_B$ as a function of the enthalpy change $\Delta H_{SR}$ calculated with Eq.(\ref{Hsr}).  As can be seen, there is an excellent correlation: the vibrational entropy change per defect increases with the growth of the enthalpy change upon structural relaxation. This fact clearly demonstrates that thermal phenomena occurring as a result of MGs' structural relaxation are governed by defects with exceptionally high vibrational entropy.

\subsubsection{Relation to the mixing entropy}

\begin{figure}[t]
\begin{center}
\includegraphics[scale=0.8]{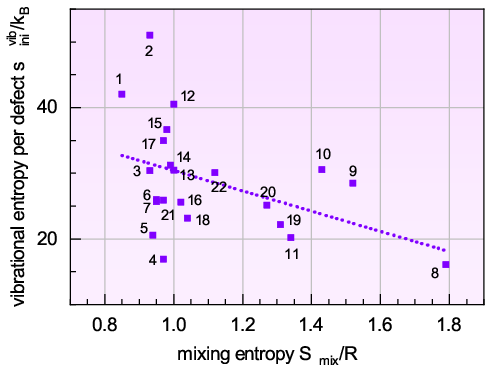}
\caption[*]{\label{Fig5.eps} Change of the vibrational entropy  per defect $s_{ini}^{vib}/k_B$ as a function of the mixing entropy $S_{mix}$. The numbers give MGs' compositions according to Table 1.} 
\end{center}
\end{figure}

As mentioned above in Introduction, the mixing entropy $S_{mix}$ is  commonly used as a parameter for MGs' characterization. Therefore, it is of interest to elucidate how the mixing entropy is related to the vibrational entropy of defects analyzed in the present work. To address this issue, Fig.\ref{Fig5.eps} presents the dependence of the vibrational entropy $s_{ini}^{vib}/k_B$, calculated using Eq.(\ref{Vibrentropy}), on the mixing entropy $S_{mix}$, which was determined with Eq.(\ref{Smix}). A clear dependence is observed: the vibrational entropy of a defect $s_{ini}^{vib}/k_B$ decreases as the mixing entropy $S_{mix}$ increases. The origin of this trend is quite obvious. As shown earlier, MGs with high mixing entropy are, in fact, inherently the most ordered, revealing low excess entropy and, consequently, reduced relaxation capability \cite{AfoninAPL2024}. This is precisely why the vibrational entropy of defects in such glasses is minimal. 

\section{Conclusions}

Based on calorimetric data obtained for 22 metallic glasses (MGs), we have calculated the atomic excess entropy $\Delta S_{at}$ relative to their crystalline counterparts as a function of temperature and thermal history. Our results reveal that $\Delta S_{at}/k_B$ is remarkably high, ranging from $0.4\;k_B$ to $1.2\;k_B$, comparable to the melting entropy of simple metals.

Using the interstitialcy theory and high-frequency shear modulus data for the as-prepared and crystallized states, we estimated the concentration of structural defects. Under the assumption that the entire excess entropy of the glass originates from its defect subsystem, we derived the entropy per defect $s_{def}/k_B$, which was found to be remarkably high, ranging from $\approx 40$ to approximately 80. Applying a general thermodynamic approach, we then calculated the configurational entropy per defect $s_{def}^{conf}$.  The vibrational entropy of the defect $s_{def}^{vib}/k_B$ was subsequently obtained as the difference between the total defect entropy $s_{def}$ and its configurational component $s_{def}^{conf}$. Our analysis reveals that defect  vibrational entropy $s_{def}^{vib}/k_B$ lies in the range of 30–60, thereby constituting the dominant contribution to the total defect entropy. A key finding is that the defect vibrational entropy $s_{def}^{vib}$  decreases as the defect concentration increases. This dependence suggests strengthening interactions among the defects, resulting in the hardening of their vibrational modes. Alternatively, this phenomenon can be explained by the tendency of defects to form clusters.

Furthermore, the variation in the defect vibrational entropy was found to scale linearly with the exothermic heat release during heating. This direct proportionality implies that the  high vibrational entropy of the defects is a crucial factor governing structural relaxation in MGs. This correlation is consistent with the observed trend of decreasing vibrational entropy with increasing mixing entropy. Since the mixing entropy constitutes an indirect indicator of relaxation ability in glasses, our results reinforce the direct link between defect vibrational entropy and the macroscopic relaxation behavior of MGs.

The findings of this work strongly support the view that the defects governing structural relaxation in MGs are analogous to dumbbell interstitial defects (elastic dipoles) in crystals, sharing their characteristic vibrational softness and giving rise to the diaelastic effect.


\end{document}